# The phase operator

Zheng-Chuan Wang

The University of Chinese Academy of Sciences, P. O. Box 4588, Beijing 100049, China, wangzc@ucas.ac.cn

## Abstract

There exists geometric phase and dynamical phase during the evolution of wavefunction in quantum systems. We show in this manuscript that both of them are the representation of the phase operator under certain eigen-basis. The phase operator is just the time evolution operator, which is in essence a gauge transformation on the initial wavefunction. The geometric phase together with dynamical phase can be related to the gauge potential of the gauge transformation by a path integral. The imaginary part of the geometric phase have a modification on the eigen-energy, while its real part will determine the stability of the initial state according to the linear stability analysis theory. Finally, we demonstrate this by an example of molecular system under the Born-Oppenheimer approximation.

# I. Introduction

It is well known that the phase of wavefunction in quantum mechanics characterize the coherence of microscopic particles, which includes both the dynamical phase and geometric phase. Generally speaking, the dynamical phase may not produce observable physical effects because it is a trivial phase, while the geometric phase can induce observable effects, i.e., the interference phenomenon. So the geometric phase had attracted much more attention since its discovery in 1984 by Berry[1]. Nowadays, it had been extended to the non-adiabatic[2] and non-Abelian case[3], and play an important role in the study of atomic and molecular physics, optics, quantum field theory[4,5], topological quantum computation as well as topological energy band theory in the condensed matter physics[6,7].

However, we will present in this manuscript that not all the phase of the wavefunction, especially the geometric phase, can be treated as a complex number. Maybe the Berry phase for a non-degenerate eigen-state accumulated during the adiabatic procedure is a simple complex number and the corresponding gauge potential is the Abelian U(1) gauge potential, but the non-Abelian gauge potential proposed by Wilczek for the N-fold degenerate states of an eigen-energy is not a complex, it is in fact a $N \times N$ matrix corresponding to a non-Abelian gauge fileds arise in the adiabatic development of quantum system[3]. Even in the case of non-adiabatic geometric phase generalized by Aharonov-Anandan[2], the wavefunction $\psi(t)$ will acquire a total phase $\phi$ which includes both the non-adiabatic geometric phase and the dynamical phase after a period $T$ for a cyclic path $|\psi(T)>=e^{i\phi}|\psi(0)>$. It should be pointed out that the wavefunction will not merely change a phase after a periodic non-adiabatic evolution, because $|\psi(T)>$ and $|\psi(0)>$may have different direction in the Hilbert space, $|\psi(T)>\neq e^{i\phi}|\psi(0)>$, except some special states, i.e., the eigen-states or the Floquet states[8], where the wavefunction only change a phase during the evolution. Actually, the non-adiabatic geometric phase is not a complex number, we will argue that the phase of wavefunction should be described by a operator, not by a complex number, the complex number is just a representation of this phase operator under certain eigen-basis.

What is the phase operator? We will demonstrate that it is exactly the time evolution operator for the wavefunction. Both the dynamical phase and geometric phase can be derived from this operator under an evolution procedure. As we proposed in Ref.[9], the time evolution operator can be viewed as a gauge transformation on the initial wavefunction, then the dynamical phase and geometric phase can be naturally obtained by the path integral of the corresponding gauge potential. Furthermore, we will prove that the geometric phase has its real and imaginary part. Employing the method proposed in Ref.[10], we show that the imaginary part have a modification on the eigen-energy of the system, while the real part will determine the stability of the initial state according to the linear stability analysis theory[11].

## II. Theoretical formalism

### II.1 Time order evolution operator as a gauge transformation

In Ref.[9], we demonstrate that the time evolution operator can be regarded as a gauge transformation on the initial wavefunction. However, the Hamiltonian in that paper doesn’t depend on time t, which means the energy of the quantum system is conservative, while the Hamiltonian which can induce the geometric phase will depend on the time via the varying parameters, then the energy of the system is not conservative. So the time evolution of the wavefunction $|\psi(\mathrm{t})>$ should be described by the time order operator $T$ as follows:

$$|\psi(\mathrm{t}')>=\widehat{\mathrm{T}}\exp[-\frac{\mathrm{i}}{\hbar}\int_{\mathrm{t}}^{\mathrm{t}'} dt''\mathrm{H}(\mathrm{R}(\mathrm{t}''))]|\psi(\mathrm{t})>, \tag{1}$$

where $\mathrm{H}(\mathrm{R}(\mathrm{t}))$ is the Hamiltonian of the system, which depends on time through the parameter $\mathrm{R}(\mathrm{t})$. If the initial state $|\psi(\mathrm{t})>$ is a non-degenerate eigen-state $|\psi_n(\mathrm{t})>$, the time evolution operator $U=\widehat{\mathrm{T}}\exp[-\frac{\mathrm{i}}{\hbar}\int_{\mathrm{t}}^{\mathrm{t}'} dt''\mathrm{H}(\mathrm{R}(\mathrm{t}''))]$ is a U(1) gauge transformation on the initial state $|\psi(\mathrm{t})>$, because the Hamiltonian depends on position and time, its generator is unit operator $\hat{\mathrm{I}}$. If the initial state is a N-fold degenerate eigen-state, then the time evolution operator $U$ is a $\mathrm{N}\times\mathrm{N}$ gauge transformation, because the Hamiltonian after the gauge transformation is $H'=UHU^{-1}=H$, which means the gauge transformation keep the energy invariant during the evolution, and the wavefunction after the gauge transformation still satisfies the Schrödinger equation $\mathrm{i}\hbar\frac{\partial}{\partial \mathrm{t}'}|\psi(\mathrm{t}')>=\mathrm{H}'|\psi(\mathrm{t}')>$. For the case of $N=2$, it is a SU(2) gauge transformation with three generators; for $N=3$, it is a SU(3) gauge transformation with 8 generators. Since it is an unitary transformation, we name it as the phase operator. In the next section, we will prove that both the geometric phase and dynamical phase can be derived from this phase operator.

## II.2 The dynamical phase and geometric phase

Let us consider the time evolution of wavefunction from the initial eigen-state $|\psi_1>$ at time $t-\Delta t$ to a state $|\psi(t)>=\sum_n c_n|\psi_n(t)>$ at time $t$, it is

$$|\psi(t)>=\widehat{T}\exp[-\frac{i}{\hbar}\int_{t-\Delta t}^{t}dt'H(R(t'))]|\psi_1(t-\Delta t)>. \tag{2}$$

The evolution may be adiabatic or non-adiabatic. If it is adiabatic, the coefficient $c_n \propto \delta_{n1}$, and if it is non-adiabatic, $c_n \neq 0$. Pre-multilying $<\psi_n(t)|$ on both sides of Eq.(2), we have

$$c_n(t)=<\psi_n(R(t))|\widehat{T}\exp[-\frac{i}{\hbar}\int_{t-\Delta t}^{t}dt'H(R(t'))]|\psi_1(t-\Delta t)>$$

$$=\exp[\frac{i}{\hbar}E_n(R(t))t]\exp[-\frac{i}{\hbar}E_1(R(t-\Delta t))(t-\Delta t)]<\psi_n(R(t))|\psi_1(R(t-\Delta t))>. \tag{3}$$

Expanding $|\psi_1(R(t-\Delta t))>$ around $|\psi_1(R(t))>$ to a Taylor series and neglecting the second and higher order terms, we have

$$<\psi_n(R(t))|\psi_1(R(t-\Delta t))>\approx 1-<\psi_n(R(t))|\frac{\partial}{\partial R}|\psi_1(R(t))>\Delta R\approx\exp[-A_{n1}], \tag{4}$$

where $A_{n1}=<\psi_n(R(t))|\frac{\partial}{\partial R}|\psi_1(R(t))>\Delta R$. Eq.(4) is similar to the geometric phase given by Kuratsuji[10], but the gauge potential accumulated by the adiabatic evolution in Ref.[10] is $A_{11}=<\psi_1(R(t))|\frac{\partial}{\partial R}|\psi_1(R(t))>$, which is a pure imaginary number, and $\exp[-A_{11}]$ is a Berry phase. However, the gauge potential $A_{n1}=<\psi_n(R(t))|\frac{\partial}{\partial R}|\psi_1(R(t))>$ obtained by the non-adiabatic procedure in the above is not a imaginary number, it is a complex number with the real and imaginary parts. Its imaginary part contribute a geometric phase $\exp[-i\mathrm{Im}<\psi_n(R(t))|\frac{\partial}{\partial R}|\psi_1(R(t))>\Delta R]$, which may have modification on the eigen-energy of the system as shown in Ref.[11]. While the real part of the gauge potential will determine the stability of the initial state according to the linear stability analysis theory as given in Ref.[11,12]. If $\mathrm{Re}<\psi_n(R(t))|\frac{\partial}{\partial R}|\psi_1(R(t))>\Delta R<0$, the initial state will lose its stability, if $\mathrm{Re}<\psi_n(R(t))|\frac{\partial}{\partial R}|\psi_1(R(t))>\Delta R>0$, the initial state will keep its stability, if $\mathrm{Re}<\psi_n(R(t))|\frac{\partial}{\partial R}|\psi_1(R(t))>\Delta R=0$, the initial state remain in the critical point.

Although $A_{nn}=<\psi_n(R(t))|\frac{\partial}{\partial R}|\psi_n(R(t))>$ is a gauge potential, which corresponds to the connection of the fibre bundle, and the Berry phases constitute a Holonomy group in the bundle. It should be noted that the total phase which contains both the geometric phase and dynamical phase correspond to the gauge transformation on the initial state, the total phase (not merely the geometric phase) is the path integral of the gauge potential corresponding to the gauge transformation. This gauge potential is also the connection of a fibre bundle which is different from the bundle for the Berry phase, because the fibre for Berry phase is a U(1) group, while the fibre for the above gauge potential $A_{mn}=<\psi_m(R(t))|\frac{\partial}{\partial R}|\psi_n(R(t))>$ is a SU(N) group. So not only the geometric phase has its geometric meaning, the dynamical phase also has its geometric meaning. On the other hand, usually the geometric phase is derived from the SchrÖdinger equation, it also has the dynamical origin, which inspires us to put the geometric phase and dynamic phase at the equal position to constitute a complete gauge potential, the dynamical phase is not a trivial phase in this sense, the gauge potential only contributed by the geometric phase without dynamical phase is incomplete.

## III. Example

As an example, we consider a molecular system under the Born-Oppenheimer approximation. The Hamiltonian for this system is

$$\mathrm{H}=H_N(P,R)+H_E(p,R,r), \tag{5}$$

where $H_N(P,R)$ is Hamiltonian of nuclei, while $H_E(p,R,r)$ is the Hamiltonian for the electrons. $\{P,R\}$ denotes the momentum and coordinate of nuclei, $\{p,r\}$ labels the momentum and coordinate of electrons. If we adopt the adiabatic approximation, which means the total wavefunction can be written as $\Psi(R,r)=\psi_n(R)\phi_n(R,r)$, where $\psi_n(R)$ and $\phi_n(R,r)$ are the eigen-states of $H_N(P,R)$ and $H_E(p,R,r)$, respectively. Then the corresponding gauge potential $\mathrm{A_{nn}}=\mathrm{i}<\psi_n(\mathrm{R(t)})\phi_n(R,r)|\frac{\partial}{\partial R}|\psi_n(\mathrm{R(t)})\phi_n(R,r)>$ is a real number. While in the non-adiabatic case, the wavefunction should be written as $\Psi(R,r)=\sum_n c_n\,\psi_n(R)\phi_n(R,r)$, where $c_n$ is the coefficient, the corresponding gauge potential can be written as $\mathrm{A_{nm}}=<\psi_n(\mathrm{R(t)})\phi_n(R,r)|\frac{\partial}{\partial R}|\psi_m(\mathrm{R(t)})\phi_m(R,r)>$, it can produce a geometric phase as $exp[-i\oint Im\,\mathrm{A_{nm}(R)dR}]$ for a certain path, which will modify the eigen-energy of the system. Now we explore the real part $exp[-\oint Re\,\mathrm{A_{nm}(R)dR}]$ of the phase. To make our calculation simply, we only take $H_2^+$ as an example. The Hamiltonian for the electron is

$$H_e=-\frac{1}{2}\nabla^2-\frac{1}{r_a}-\frac{1}{r_b}, \tag{6}$$

with $r_a$ and $r_b$ the distance between the electron and the two nuclei. The electronic wavefunction for the ground state is

$$\psi_{\pm}=C_{\pm}(\psi_a\pm\psi_b), \tag{7}$$

where $C_{\pm}=(2\pm 2\mathrm{Y})$ is the normalizing constant, where $\mathrm{Y}=(\psi_a,\psi_b)$, $\pm$ correspond to the even and odd parity states, respectively. According to Ref.[13], the wavefunction $\psi_a$ and $\psi_b$ can be approximated as the temperature-dependent form, they are:

$$\psi_a=\frac{\lambda^{3/2}}{\sqrt{\pi}}\mathrm{e}^{-\lambda r_a} \text{ and } \psi_b=\frac{\lambda^{3/2}}{\sqrt{\pi}}\mathrm{e}^{-\lambda r_b}, \tag{8}$$

where $\lambda=(\pi n_0 e^{-\frac{\varepsilon}{k_B T(r)}})^{1/3}$. The energies corresponding to $\psi_{\pm}$ are

$$E_{\pm}=\frac{1}{R}-\frac{1}{2}\lambda^2+\frac{\lambda(\lambda-1)-\Pi\pm(\lambda-2)\Sigma}{1\pm\Upsilon}, \tag{9}$$

where $\Pi=\frac{1}{R}[1-(1+\lambda \mathrm{R})\mathrm{e}^{2\lambda \mathrm{R}}]$, $\Sigma=\lambda(1+\lambda \mathrm{R})\mathrm{e}^{-\lambda \mathrm{R}}$.

If we only consider the relative movement of the two H nuclei under the adiabatic approximation, its eigen-equation is

$$[-\frac{\hbar^2}{2\mu}\nabla_{\mathrm{R}}^2+V_{eff}(R)]\psi(R)=E\psi(R), \tag{10}$$

where $V_{eff}(R)=\varepsilon_n(R)+\frac{\hbar^2}{2\mu}(<\nabla_R\phi_n(R,r)|\nabla_R\phi_n(R,r)>-a_{nn}^2)$, $\mathrm{a}_{\mathrm{nn}}=\mathrm{i}<\phi_n(R,r)|\frac{\partial}{\partial R}|\phi_n(R,r)>$, $\psi(R)=\frac{\chi(R)}{R}Y_l^m(\theta,\varphi)$, where $\chi(R)\propto e^{-\alpha^2\xi^2/2}H_\nu(\alpha\xi)$, $R-R_0=\xi$, $R_0$ is the minimum point of $V_{eff}(R)$, $\frac{1}{2}V_{eff}^{''}(R_0)=\frac{1}{2}\mu\omega_0^2$, $\alpha=\sqrt{\mu\omega_0/\hbar}$, $H_\nu(\alpha\xi)$ is the Hermite function, $Y_l^m(\theta,\varphi)$ is the spherical harmonic function. Then the corresponding gauge potential can be expressed as $\mathrm{A}_{\nu\nu'}=<\frac{\chi_\nu(R)}{R}Y_l^m(\theta,\varphi)|\frac{\partial}{\partial R}|\frac{\chi_{\nu'}(R)}{R}Y_l^m(\theta,\varphi)>$.

For simplicity, we choose $\mathrm{l}=1,\mathrm{m}=0,\nu=1$ for the final state, and $\mathrm{l}=1,\mathrm{m}=0,\nu=0$ for the initial state. The numerical result for the gauge potential is plotted in Fig.1 at temperature 100K, we can see that it oscillates obviously around 2 (atomic unit), because the stable distance of two nuclei in $H_2^+$ is 2.08, the gauge potential has big value around this stable distance. The geometric phase as a function of temperature is shown in Fig.2, it increases with temperature slightly, because the variation of energy caused by the thermal fluctuation is

~$k_BT=8.617\times10^{-5}eVK^{-1}\times300K=0.02585eV$, while the zero-point energy for the oscillation of $H_2^+$ is about $0.248eV$, so the energy of thermal fluctuation is smaller than the zero-point energy, then the variation of geometric phase by the temperature change is small in $H_2^+$. The real part of the geometric phase vs temperature is drawn in Fig.3, it decreases with the temperature and keep the positive value within this temperature range. According to the linear stability theory[11,12], the initial state $l=1,m=0,\nu=0$ will lose its stability and jump to the state $l=1,m=0,\nu=1$.

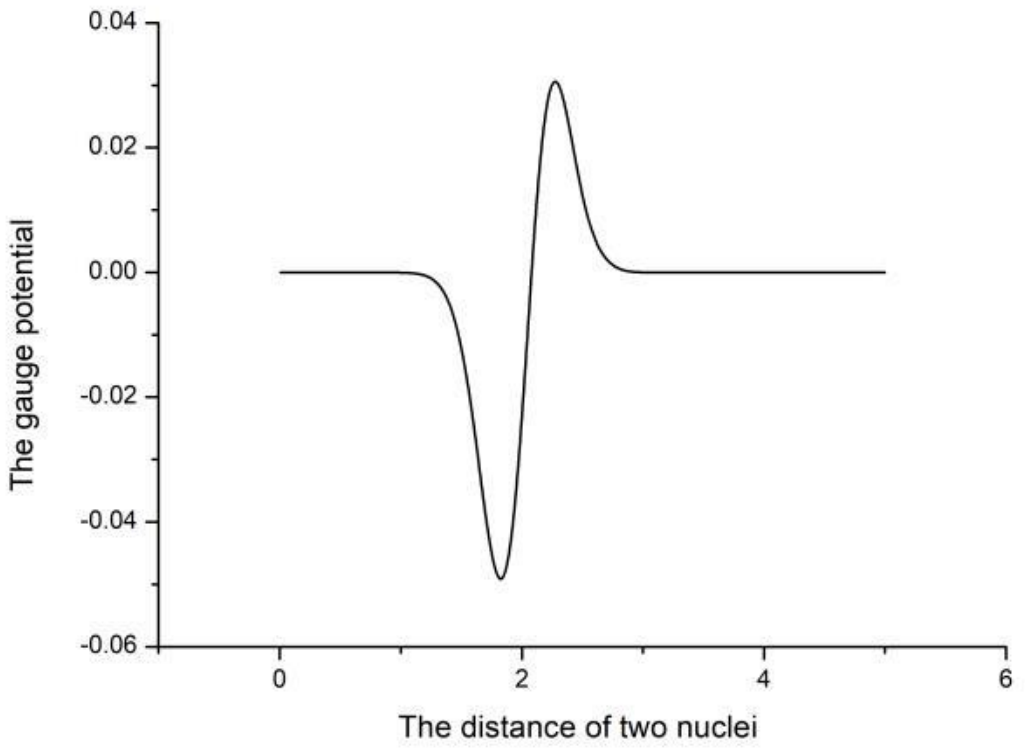

Fig.1 The gauge potential varies with the distance of two nuclei (atomic unit) at 100K.

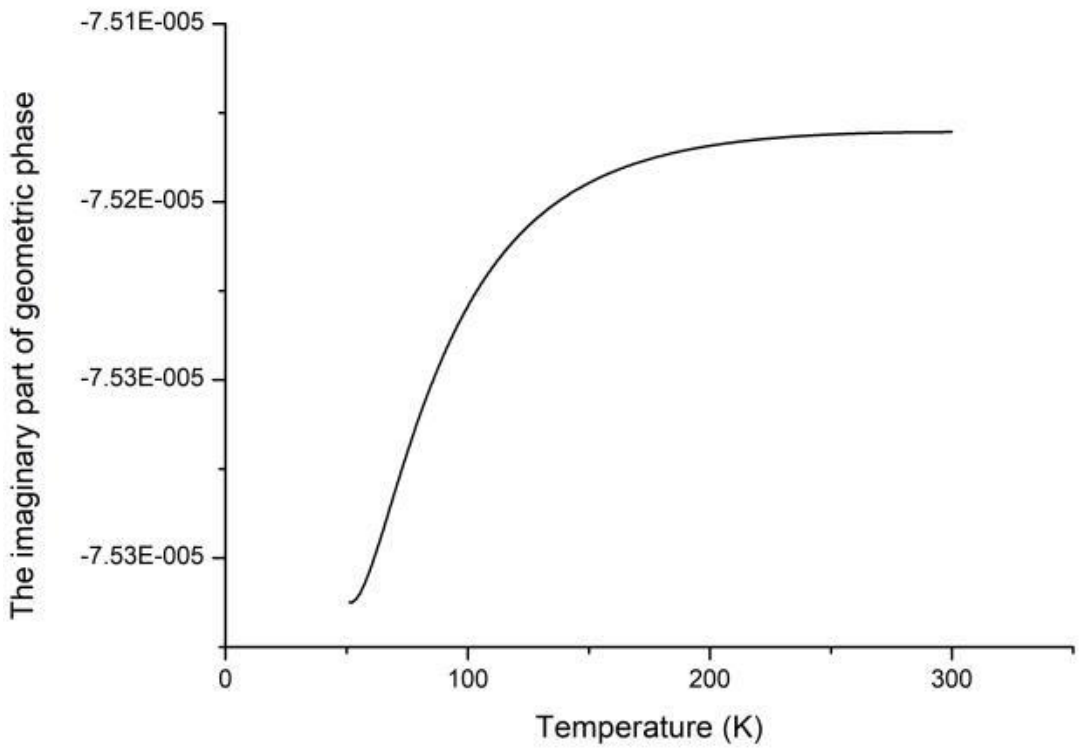

Fig.2 The imaginary part of geometric phase vs temperature.

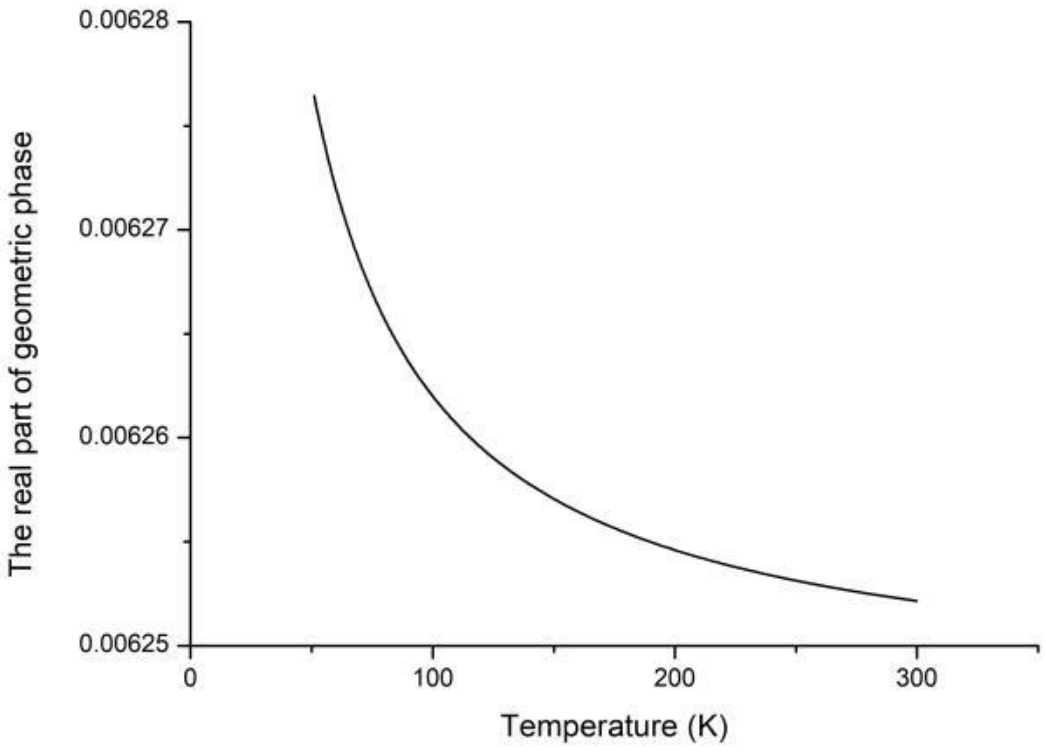

Fig.3 The real part of geometric phase vs temperature

## IV. Summary and discussions

In this manuscript, we derive both the geometric phase and dynamical phase from a time evolution operator, which is named as the phase operator. The phase operator is in fact a gauge transformation on the initial state, then the total phase including both the dynamical phase and geometric phase can be related to the gauge potential concerning with the gauge transformation. This gauge potential corresponds to the connection in the fibre bundle concerning with the gauge transformation, which is different from the connection or fibre bundle constituting by the Berry phase as given in Ref.[14], because our gauge potential contains the contribution of the dynamical phase, which is not trivial at all.

Although we name $\exp[-\frac{\mathrm{i}}{\hbar}\mathrm{E_n(R(t))t}]$ as the dynamical phase, and $\exp[-\mathrm{iIm}<\psi_n(\mathrm{R(t)})|\frac{\partial}{\partial R}|\psi_1(\mathrm{R(t)})>\Delta \mathrm{R}]$ as the geometric phase, both of them can be derived from the Schrödinger equation and have the dynamical origin. On the other hand, as we shown in the above, the dynamical phase also has contribution on the gauge potential concerning with the gauge transformation, so it has geometric meaning, too. Only the total phase including both dynamical and geometric phase is complete, they contribute the complete gauge potential. Only the contribution of geometric phase on the gauge potential of gauge transformation is incomplete.

## Acknowledgments

This study is supported by the National Key R&D Program of China (Grant No. 2022YFA1402703).

## Data Availability Statement

Data sets generated during the current study are available from the corresponding author on reasonable request.

## Additional information

Competing interest statement: The authors declare that they have no competing interests.